\documentclass[conference,9pt]{IEEEtran}
\IEEEoverridecommandlockouts
\usepackage{cite}
\usepackage{enumitem}
\usepackage{amsmath,amssymb,amsfonts}

\usepackage{graphicx}
\usepackage{textcomp}
\usepackage{xcolor}
\usepackage{booktabs}

\usepackage{tabularx}
\usepackage{multirow}
\usepackage{placeins}
\usepackage[normalem]{ulem}
\usepackage[hidelinks]{hyperref}

\begin{document}

\title{Retrieval Is Not Enough: Rethinking Retrieval-Augmented Generation for Agentic High-Level Synthesis Optimization}

\author{
    \IEEEauthorblockN{
        Hao Yang\textsuperscript{1},
        Yuchao Liao\textsuperscript{2},
        Nan Wu\textsuperscript{1}
    }
    \IEEEauthorblockA{
        \textsuperscript{1}George Washington University,
        \textsuperscript{2}Cadence Design Systems, Inc.\\
        \{hao.yang, nan.wu\}@gwu.edu, yuchao@cadence.com
    }
}

\maketitle

\begin{abstract}
Retrieval-augmented generation (RAG) is increasingly explored for high-level synthesis (HLS) optimization, but existing approaches typically rely on fixed RAG pipelines without systematically examining how retrieval, generation, and synthesis feedback jointly affect downstream quality-of-results (QoR). This raises a fundamental question: what makes RAG effective for agentic HLS optimization beyond simply retrieving relevant knowledge?

In response, we systematically investigate the design of RAG-driven agentic HLS optimization across four key stages: chunking, indexing, retrieval, and generation. We establish a unified framework that automatically constructs and exposes a broad directive search space to the agent and incorporates synthesis-guided feedback, enabling systematic evaluation of how RAG design choices and feedback influence downstream optimization. To support this investigation, we construct an HLS optimization dataset spanning 112 tasks, capturing design semantics, explored directive configurations, synthesis outcomes, and optimization evidence. We further examine the relationship between retrieval quality and synthesis-verified optimization performance by jointly evaluating retrieval metrics, synthesis success, speedup, and query/generation cost.
Our evaluation identifies an effective single-shot RAG configuration achieving a $3.000\times$ all-task speedup, outperforming vanilla LLM ($1.179\times$) and RAG-based RALAD ($1.953\times$). With three proposals, synthesis-guided feedback further improves speedup to $3.420\times$. These findings demonstrate that effective RAG-driven HLS optimization depends not only on retrieving relevant knowledge, but also on how optimization opportunities are exposed, retrieved evidence is utilized, and synthesis feedback guides subsequent decisions.

\end{abstract}

\section{Introduction}

High-level synthesis (HLS) optimization is an experience-driven and target-dependent decision problem. The search space of directive combinations and parameter configurations grows combinatorially with design complexity~\cite{zhao2017comba}. Existing HLS design space exploration (DSE) methods seek either to accelerate individual evaluation passes~\cite{wu2022high} or to improve exploration efficiency~\cite{sohrabizadeh2022autodse}. Recent advances in large language models (LLMs) further enable increasingly automated HLS optimization via pragma generation, code transformation, tool interaction, and iterative refinement~\cite{prakriya2025lift,li2026chathls,liao2024llms}.

Despite differences across designs, similar computational structures, performance bottlenecks, and optimization opportunities frequently recur, making prior experience valuable for optimizing new designs. Retrieval-augmented generation (RAG) provides a natural mechanism to transfer such knowledge to LLMs by retrieving optimization examples, repair templates, architectural knowledge, tool documentation, and prior optimization outcomes~\cite{ralad,xu2026hlsrewriter,mashnoor2025timelyhls,zou2026agrefactor,nallathambi2026a3d,sharma2026llm}. By grounding generation in observed HLS behaviors, RAG offers the potential to reuse optimization knowledge across designs rather than relying solely on LLM parametric knowledge.

However, \uline{retrieving relevant knowledge alone does not ensure effective HLS optimization.} The ultimate objective is to translate prior optimization experience into legal and high-quality design decisions. This requires identifying transferable optimization evidence, designing RAG pipelines that effectively utilize such evidence, and translating generated decisions into synthesis-verified improvements. There are three challenges.

\textbf{First, effective knowledge transfer requires identifying optimization-relevant evidence beyond textual similarity.}
HLS optimization is constrained by design properties and target conditions: the effectiveness and legality of a directive depend on source-code structure, loop and memory organization, target device and clock frequency, resource constraints, and synthesis-reported bottlenecks~\cite{amd2026vitis}.
Thus, textually similar designs may require different optimization actions, while textually dissimilar designs may exhibit similar bottlenecks and benefit from common optimization mechanisms.

\textbf{Second, RAG is a multi-stage pipeline whose components jointly shape downstream optimization.}
Chunking determines how prior optimization experience is represented; indexing determines how that evidence is organized; retrieval determines which evidence is selected for the target; and generation determines how retrieved evidence is translated into optimization actions. 
Existing HLS-RAG approaches typically adopt specific end-to-end pipelines~\cite{ralad,xu2026hlsrewriter,mashnoor2025timelyhls,zou2026agrefactor,nallathambi2026a3d,sharma2026llm}, leaving limited understanding of which design choices improve synthesis-verified quality-of-results (QoR) and whether improvements in retrieval quality translate into better optimization outcomes.

\textbf{Third, retrieved knowledge must be translated into actionable and verifiable optimization decisions.} Retrieved examples may not capture all optimization opportunities available in a target design, motivating the automatic identification of applicable directive choices. Moreover, the effectiveness of proposed configurations cannot be reliably inferred from historical evidence alone and must be evaluated through the design flow. Synthesis outcomes provide design-specific feedback on configuration validity and QoR, enabling subsequent optimization decisions to be refined based on observed results.

These challenges motivate a central question: \textit{What makes RAG effective for agentic HLS optimization beyond retrieving relevant knowledge?} Specifically, we investigate how design choices across the RAG pipeline influence downstream optimization, how retrieved evidence can be translated into actionable design decisions, and how synthesis feedback can support iterative refinement.

To address these challenges, we develop a unified framework for systematically investigating RAG-driven agentic HLS optimization. The framework automatically constructs design-specific directive action spaces and decomposes RAG into four stages (i.e., chunking, indexing, retrieval, and generation), enabling controlled comparisons of alternative strategies through synthesis-verified QoR. Beyond single-shot optimization, we incorporate synthesis-guided feedback to refine subsequent optimization proposals. To support reproducible evaluation and knowledge reuse, we construct a dataset spanning 112 HLS tasks, capturing design semantics, explored directive configurations, synthesis outcomes, and optimization evidence. These components enable us to investigate how RAG design choices translate into optimization effectiveness rather than merely improving retrieval quality.

Our contributions are summarized as follows.
\begin{itemize}[leftmargin=*]
\item \textbf{A unified framework for RAG-driven agentic HLS optimization.}
We develop a framework that automatically constructs design-specific directive action spaces and supports synthesis-guided iterative refinement. By exposing optimization opportunities without manual per-kernel pragma annotation, the framework provides a consistent environment for evaluating alternative RAG strategies through synthesis-verified QoR.

\item \textbf{A systematic investigation of RAG design choices.}
We decompose the RAG pipeline into four stages: chunking, indexing, retrieval, and generation, and evaluate alternative strategies under consistent synthesis settings. By connecting retrieval-quality indicators with synthesis success, optimization speedup, and query/generation cost, we characterize how different RAG designs affect optimization effectiveness.

\item \textbf{A reusable HLS optimization knowledge dataset.}
We construct a dataset spanning 112 HLS tasks from 15 benchmark suites and open-source projects, capturing design semantics, explored directive configurations, synthesis outcomes, and optimization evidence. The dataset enables reproducible comparisons and supports retrieval and reuse of optimization experience across designs.

\item \textbf{Cross-stage insights and synthesis-verified optimization gains.}
Our evaluation identifies effective strategies for preserving code context, combining textual and structural retrieval, enriching queries, and incorporating synthesis feedback. Our results reveal that higher evidence coverage, positive retrieval hits, and retrieval diversity do not consistently yield better downstream QoR. The selected single-shot configuration achieves a $3.000\times$ all-task speedup, compared with $1.179\times$ for vanilla LLM and $1.953\times$ for RAG-based RALAD~\cite{ralad}. With three proposals, synthesis-guided feedback further improves speedup to $3.420\times$.

\end{itemize}

\section{Related Studies and Motivations}

HLS optimization is typically formulated as a design space exploration (DSE) problem, where pragma configurations and architectural choices are searched to optimize quality-of-results (QoR) under design constraints. Recent learning-based approaches further incorporate surrogate models, reinforcement learning, and Bayesian optimization to improve exploration efficiency~\cite{sohrabizadeh2022autodse,wu2022ironman,ahmed2024autohls,bai2024learning,qin2024cross}. The growing interest in learning-based HLS has also motivated the release of HLS datasets and benchmarks~\cite{dataset_forgebench,hlsTrans}, while ForgeHLS~\cite{dataset_forgehls} further expands the availability of HLS design data for model development and evaluation. However, these datasets primarily capture DSE configurations and their corresponding QoRs, without explicitly modeling semantic and functional relationships across designs. \textit{This motivates an HLS knowledge base that integrates design semantics, structural relationships, directive configurations, and synthesis outcomes to support knowledge transfer across designs.}

Recent advances in LLMs have enabled increasingly automated HLS optimization through pragma insertion, code transformation, synthesis feedback, and iterative refinement~\cite{prakriya2025lift}, while RAG-based approaches further leverage external knowledge and prior optimization experience~\cite{ralad,mashnoor2025timelyhls,xu2026hlsrewriter,sharma2026llm}. Emerging agentic frameworks, including ChatHLS~\cite{li2026chathls}, ContractHIL-HLS~\cite{zhang2026contracthil}, AgRefactor~\cite{zou2026agrefactor}, and A3D~\cite{nallathambi2026a3d}, further introduce tool interaction and iterative decision making.
However, existing HLS-RAG approaches typically instantiate specific retrieval pipelines without systematically comparing design choices across RAG stages, while synthesis feedback is not consistently leveraged to guide subsequent optimization. Consequently, it remains unclear how different RAG strategies affect downstream QoR, why certain strategies are more effective for particular designs, and how newly generated synthesis evidence should inform subsequent actions. \textit{These limitations motivate a unified investigation of RAG pipeline design and synthesis-guided refinement, focusing on how retrieved knowledge translates into effective, synthesis-verified HLS optimization.}

\section{HLS Knowledge Representation and Design Space Construction}
\label{sec:dataset_org}

\subsection{Optimization Knowledge Base}

\begin{table}[t]
\centering
\caption{Overview of HLS benchmark tasks.}
\vspace{-5pt}
\label{tab:dataset_overview}
\footnotesize
\setlength{\tabcolsep}{1.5pt}
\renewcommand{\arraystretch}{0.9}
\resizebox{\columnwidth}{!}{%
\begin{tabular}{@{}cccccc@{}}
\toprule
\textbf{Source group} & \textbf{\#Tasks} & \textbf{Source group} & \textbf{\#Tasks} & \textbf{Source group} & \textbf{\#Tasks} \\
\midrule
PolyBench~\cite{dataset_polybench} & 23 &
Stream-HLS~\cite{dataset_streamhls} & 7 &
FlowGNN~\cite{dataset_flowgnn} & 2 \\

Vitis examples~\cite{dataset_vitis} & 20 &
HLS algorithms~\cite{dataset_forgehls} & 7 &
Rosetta~\cite{dataset_rosetta} & 2 \\

ForgeBench~\cite{dataset_forgebench} & 15 &
CHStone~\cite{dataset_chstone} & 4 &
PP4FPGA~\cite{dataset_pp4fpga} & 1 \\

MachSuite~\cite{dataset_machsuite} & 12 &
C2HLSC~\cite{dataset_c2hlsc} & 4 &
GNNBuilder~\cite{dataset_gnnbuilder} & 1 \\

Operators~\cite{dataset_forgehls} & 10 &
RTL-oriented HLS~\cite{dataset_forgehls} & 3 &
LeetCode HLS~\cite{dataset_forgehls} & 1 \\
\midrule
\textbf{Total tasks} & \textbf{112} &
\textbf{DSE configurations} & \textbf{624} &
\textbf{Mean loops/task} & \textbf{7.14} \\
\bottomrule
\end{tabular}%
}
\vspace{-5pt}
\end{table}

The optimization knowledge base comprises 112 HLS tasks and 624 explored DSE configurations, as summarized in Table~\ref{tab:dataset_overview}.
The tasks are drawn from 15 benchmark suites and open-source projects and span diverse applications, including numerical computation, cryptography, graph processing, and streaming workloads.
Each task specifies a top-level function, its project source files, and synthesis settings.

For each task, we construct a minimal-pragma baseline containing only interface and necessary reporting directives, along with multiple explored DSE configurations using optimization pragmas from existing open-source implementations or generated using ForgeHLS~\cite{dataset_forgehls}.
All baselines and explored configurations are synthesized using Vitis HLS 2024.2 with a 10-ns target clock.
The collected dataset spans five device configurations, with 91 of the 112 tasks targeting the Alveo U250.

Each explored DSE configuration records the source context, applied directives, synthesis reports, resulting latency, and target hardware and tool settings. We derive retrieval representations from these records by extracting structural metadata, including functions, loops, arrays, and memory accesses, and constructing cross-design relationships based on structural and memory-access similarities. Each retrieval chunk remains associated with its originating DSE configuration, preserving the connection between retrieved evidence and observed synthesis outcomes.

\begin{figure*}[t]
    \centering
    \includegraphics[width=\linewidth]{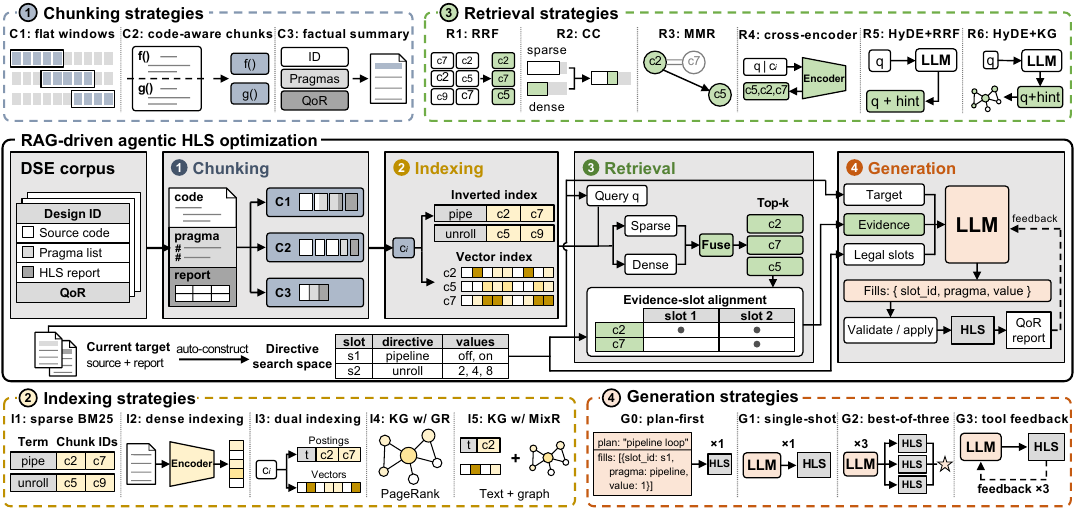}
    \vspace{-10pt}
    \caption{Overview of the proposed framework. Historical HLS optimization records are organized into reusable knowledge representations, while target-specific directive action spaces are automatically constructed from the input design. The framework integrates chunking, indexing, retrieval, and generation with synthesis evaluation and feedback-guided refinement.}
    \label{fig:overview}
    \vspace{-10pt}
\end{figure*}

\subsection{Task-Specific Directive Search Space}
\label{sec:search_space}

For each target optimization task, we automatically construct a directive search space from its source code and baseline synthesis report.
We use Tree-sitter~\cite{treesitter} to parse project source files into abstract syntax trees (ASTs) and extract four types of entities: \emph{functions}, \emph{loops}, \emph{arrays}, and \emph{call sites}. Functions identify function-level optimization targets; loops capture their scope, source location, nesting structure, bounds, and array accesses; arrays record their scope and dimensions; and call sites represent inter-function relationships. We further resolve constant expressions to recover loop bounds when available. 

Based on the extracted entities, we construct pragma slots corresponding to applicable directive families. Loops support pipeline, unroll, and loop flattening directives; functions support dataflow and inline directives; and arrays support partitioning, reshaping, and storage-binding directives. Call sites provide structural context for function-level optimization rather than serving as independent pragma targets.
Applicable directive locations and parameter choices are instantiated according to the target design structure, exposing optimization opportunities without manual per-kernel pragma annotation.

Retrieved configurations serve as optimization evidence rather than predefined actions to be transferred directly to the target design.
By separating historical evidence from target-specific directive choices, the framework enables retrieved knowledge to guide optimization while keeping generated configurations grounded in the available action space of the current design.
\begin{table*}[t]
\centering
\small
\caption{End-to-end HLS optimization on 112 tasks, comparing optimization quality and candidate reliability across LLM-based methods.}
\vspace{-8pt}
\label{tab:end_to_end_comparison}
\setlength{\tabcolsep}{10pt}
\renewcommand{\arraystretch}{0.9}
\resizebox{\textwidth}{!}{%
\begin{tabular}{@{}lcccccc@{}}
\toprule
\multirow{2}{*}{\textbf{Method}}
& \textbf{Speedup on own-}
& \textbf{Speedup on common-}
& \textbf{Speedup on}
& \textbf{Speedup vs.}
& \textbf{Win rate vs.}
& \textbf{Synthesis} \\
& \textbf{valid set ($n$) $\uparrow$}
& \textbf{valid set ($n$) $\uparrow$}
& \textbf{all tasks ($n$) $\uparrow$}
& \textbf{Vanilla $\uparrow$}
& \textbf{Vanilla (\%) $\uparrow$}
& \textbf{success (\%) $\uparrow$} \\
\midrule
Vanilla LLM
& 1.435$\times$ (51)
& 1.392$\times$ (28)
& 1.179$\times$ (112)
& 1.000$\times$
& 0.00
& 45.54 \\

Structured LLM
& 1.881$\times$ (101)
& 1.697$\times$ (28)
& 1.768$\times$ (112)
& 1.500$\times$
& 35.71
& 90.18 \\

ChatHLS~\cite{li2026chathls}
& 1.596$\times$ (81)
& 1.439$\times$ (28)
& 1.402$\times$ (112)
& 1.190$\times$
& 23.21
& 72.32 \\

RALAD~\cite{ralad}
& 2.057$\times$ (104)
& 1.450$\times$ (28)
& 1.953$\times$ (112)
& 1.657$\times$
& 38.39
& \textbf{92.86} \\

Ours (C2+I3+R5+G1)
& \textbf{3.341$\times$} (102)
& \textbf{2.578$\times$} (28)
& \textbf{3.000$\times$} (112)
& \textbf{2.545$\times$}
& \textbf{69.64}
& 91.07 \\
\bottomrule
\end{tabular}}
\par\smallskip
\begin{minipage}{\textwidth}
\footnotesize\centering
Speedups are reported as geometric means across tasks.
Own-valid sets include tasks with valid positive-latency outcomes for each individual method, while the common-valid set is the intersection of such tasks across all methods being compared.
The all-task set includes all 112 tasks and assigns invalid outcomes $1\times$.
Success counts tasks with a successfully applied and synthesized proposal.
Speedup vs. Vanilla is the ratio of each method's all-task geometric-mean speedup to that of Vanilla LLM.
Win rate compares per-task speedup with Vanilla LLM; ties are excluded from wins.
All LLM-based methods use \texttt{gpt-5.6-sol} for optimization generation with reasoning disabled.
\end{minipage}
\vspace{-15pt}
\end{table*}

\section{Designing Effective RAG for Agentic HLS Optimization}

Effective RAG-driven HLS optimization requires more than retrieving relevant examples: historical optimization experience must be represented, accessed, selected, and translated into decisions that improve downstream QoR. As illustrated in Fig.~\ref{fig:overview}, we investigate four interconnected RAG stages: (1) chunking, which balances context preservation and compression; (2) indexing, which organizes evidence for lexical, semantic, and structural access; (3) retrieval, which selects evidence through relevance estimation, diversity, and query alignment; and (4) generation, which translates evidence into optimization proposals and incorporates synthesis feedback for iterative refinement.

We formulate HLS optimization as selecting appropriate directives and parameter values for the target design. We evaluate alternative design choices at each stage through synthesis-verified downstream QoR. All strategies share the same task-specific directive search space described in Section~\ref{sec:search_space}, enabling controlled comparisons without changing the optimization actions available to the agent.

\subsection{Chunking: Preserving Optimization Context}
The representation of historical optimization experience determines what information is available for knowledge transfer.
HLS optimization evidence couples source-code structure, directive configurations, and measured synthesis outcomes, making context preservation important for assessing the applicability of prior optimizations. We consider three chunking strategies: \textbf{C1: flat windows}, which split the source sequentially into overlapping windows without considering code or section boundaries~\cite{qu2025semantic}; \textbf{C2: code-aware chunks}, which favor code and section boundaries to preserve local context~\cite{oh2026late}; and \textbf{C3: factual summaries}, which extract explicit directive settings and QoR facts into a compact representation~\cite{sarthi2024raptor,chen2024dense}. C1 versus C2 isolates the effect of boundary-aware segmentation, while C3 tests whether a compact factual representation can substitute for richer source context.
All three methods use the same maximum chunk size of 500 lexical tokens and 3,000 characters, with up to 50 tokens of complete-line overlap; the actual chunk lengths and corpus sizes may differ.

\subsection{Indexing: Complementary Access to Optimization Knowledge}
Effective knowledge reuse depends on how historical evidence can be accessed and matched to a target optimization problem.
Lexical similarity captures exact directive names and source terminology, semantic representations capture related optimization concepts, and structural relationships provide additional information about design characteristics and optimization mechanisms.
We investigate whether these signals individually or jointly support more effective downstream optimization.
\textbf{I1: sparse BM25}~\cite{robertson2009bm25} indexes chunks by their terms, preserving exact directive names and source/report terminology. \textbf{I2: dense indexing}~\cite{zhang2025qwen3embedding} represents each chunk with a semantic embedding, preserving similarity even when wording differs. \textbf{I3: dual indexing} maintains both sparse and dense indexes and combines their rankings through reciprocal rank fusion (RRF)~\cite{RRF}, so lexical and semantic signals can be used together without directly comparing their score scales.

We further extend the index with explicit structural relationships among evidence units. \textbf{I4: KG w/ GR} organizes evidence units into a knowledge graph (KG)~\cite{hogan2021knowledge} and uses personalized PageRank~\cite{jeh2003scaling} to rank chunks based on both target-bottleneck structural matches and text relevance to the original query. \textbf{I5: KG w/ MixR} combines text-based and graph-based signals. It first forms a candidate pool from text-RRF and graph-ranked chunks, and then ranks the pooled chunks using fixed lexicographic criteria: structural support, visible directive/QoR completeness, past QoR outcomes, diversity of source-specific optimization actions, and relevance, followed by a deterministic tie-break. I5 therefore tests whether combining textual and structural signals with explicit evidence-quality criteria improves final evidence selection.

\subsection{Retrieval: Selecting Transferable Optimization Evidence}
Access to relevant historical evidence does not necessarily imply that the selected evidence will improve optimization decisions.
Beyond matching the target query, effective retrieval must consider complementary optimization mechanisms, evidence redundancy, and the alignment between target characteristics and historical experience.
We investigate six retrieval strategies that vary evidence fusion, diversity, relevance estimation, and query enrichment. All strategies select the top-3 chunks.

R1--R5 operate over the fixed dual index. \textbf{R1: RRF} serves as a rank-based fusion baseline that combines sparse and dense rankings without score calibration~\cite{RRF}. \textbf{R2: CC} combines min--max-normalized sparse and dense scores with equal weights~\cite{fox1994combination,bruch2024fusion}, testing whether score magnitudes provide useful information beyond rank fusion. \textbf{R3: MMR} balances relevance and redundancy, testing whether a more diverse retrieved evidence set is beneficial~\cite{carbonell1998mmr}. \textbf{R4: cross-encoder reranking} jointly scores the query and each candidate to provide finer-grained relevance estimates~\cite{nogueira2019passage}. \textbf{R5: HyDE+RRF} reformulates the query using a hypothetical document (HyDE)~\cite{gao2022precise} before RRF-based ranking, testing whether query expansion better aligns the target with the language of stored evidence. \textbf{R6: HyDE+KG} tests whether query reformulation complements graph-assisted evidence selection. It combines HyDE-based text candidates with graph-ranked candidates and applies the same fixed evidence-quality selector used in the graph-based indexing setting.

\subsection{Generation: From Retrieved Evidence to Synthesis-Guided Optimization}
The effectiveness of retrieved knowledge ultimately depends on how it is translated into executable optimization proposals.
Different generation strategies may affect both the quality and reliability of directive configurations, while synthesis outcomes provide additional evidence for refining subsequent decisions.
We investigate four strategies that distinguish explicit planning, single-shot generation, independent sampling, and synthesis-guided refinement.
\textbf{G0: plan-first} requests a short decision plan followed by one executable configuration under a single-proposal budget~\cite{wang2023plan}, testing whether explicit planning improves generation without increasing the proposal budget.
\textbf{G1: single-shot} generates one executable configuration in a single attempt.
\textbf{G2: best-of-three} tests whether additional independent samples improve the result.
\textbf{G3: tool feedback} uses the same three-proposal budget as G2, but conditions later proposals on the preceding attempt's application status, synthesis outcome, available QoR, and current best-candidate status. 
Failed synthesis provides no valid QoR, but its failure status can still inform subsequent proposals. Comparing G2 with G3 isolates the contribution of synthesis-guided refinement beyond independent sampling under the same three-proposal budget.
G2 and G3 reuse the G1 proposal as their first candidate and apply the same latency-first candidate-selection rule with baseline retention. Feedback is bounded rather than unrestricted accumulation.

\section{Experiments}
\subsection{Experiment Setup}%
We evaluate all 112 HLS tasks using \texttt{gpt-5.6-sol} with reasoning disabled and temperature $0.2$. During optimization, we target the Xilinx Alveo U250 FPGA, with all candidates for a given task evaluated against the same device and baseline latency. Evaluation is based on HLS synthesis, with a nominal timeout of 600\,s and recorded exceptions.

We use speedup as the primary optimization objective, computed as
$\hat{s}_t=\max(1,L_t^0/L_t)$,
where $L_t^0$ and $L_t$ denote the baseline and optimized latency for task $t$, respectively. Failed or invalid candidates are assigned $1\times$, indicating no improvement over the baseline and avoiding undefined or misleading speedup ratios when synthesis does not produce a valid latency.
We additionally report several evaluation metrics, such as index-query latency, synthesis success rate, and retrieval-quality indicators (coverage@3, positive hit@3, and evidence novelty, as detailed in Tables~\ref{tab:chunking_ablation}, \ref{tab:index_ablation}, and~\ref{tab:retrieval_ablation}).
Index-query latency is measured on a local server equipped with two Intel Xeon Gold 6330 processors running at 2.00~GHz, 768~GiB of RAM, and an NVIDIA RTX A6000 GPU.

Our evaluation first compares end-to-end HLS optimization quality against existing LLM-based approaches. We then systematically investigate how design choices across chunking, indexing, retrieval, and generation affect downstream QoR, including the roles of retrieval quality and synthesis-guided refinement. The retrieval corpus includes historical DSE configurations from the evaluated tasks, allowing same-task evidence when available. These records provide optimization context for generation, while newly proposed configurations are independently applied and synthesized to measure their QoR.

\begin{table*}[t]
\centering
\caption{Comparison of Chunking Representations}
\vspace{-6pt}
\label{tab:chunking_ablation}
\small
\renewcommand{\arraystretch}{0.9}
\setlength{\tabcolsep}{2pt}
\resizebox{\textwidth}{!}{%
\begin{tabular}{@{}
>{\centering\arraybackslash}p{3.8cm}
>{\centering\arraybackslash}p{2.6cm}
>{\centering\arraybackslash}p{2.2cm}
>{\centering\arraybackslash}p{2.4cm}
>{\centering\arraybackslash}p{2.5cm}
>{\centering\arraybackslash}p{3cm}
>{\centering\arraybackslash}p{2.2cm}
>{\centering\arraybackslash}p{2.2cm}
@{}}
\toprule
\multirow{2}{*}{\textbf{Method}}
& \textbf{Evidence}
& \textbf{Number of}
& \textbf{Chunk}
& \textbf{Speedup on own-}
& \textbf{Speedup on common-}
& \textbf{Speedup on}
& \textbf{Synthesis} \\
& \textbf{coverage@3 (\%) $\uparrow$}
& \textbf{chunks}
& \textbf{length}
& \textbf{valid set ($n$) $\uparrow$}
& \textbf{valid set ($n$) $\uparrow$}
& \textbf{all tasks ($n$) $\uparrow$}
& \textbf{success (\%) $\uparrow$} \\
\midrule
C1: flat windows~\cite{qu2025semantic}
& 73.21
& 24,559
& 462.43
& 3.176$\times$ (96)
& 3.203$\times$ (91)
& 2.693$\times$ (112)
& 85.71 \\

C2: code-aware chunks~\cite{oh2026late}
& 76.79
& 24,617
& 461.39
& \textbf{3.427$\times$} (96)
& \textbf{3.391$\times$} (91)
& \textbf{2.874$\times$} (112)
& 85.71 \\

C3: factual summaries~\cite{sarthi2024raptor}
& \textbf{88.39}
& 899
& 358.69
& 2.870$\times$ (99)
& 2.970$\times$ (91)
& 2.539$\times$ (112)
& \textbf{88.39} \\
\bottomrule
\end{tabular}}
\par\smallskip
\begin{minipage}{\textwidth}
\footnotesize\centering
Evidence coverage@3 indicates whether the top-3 retrieved chunks contain complete historical pragma configurations with paired QoR. Chunk length is measured in lexical tokens. The common-valid intersection ($n=91$) is stage-specific.
\par
\end{minipage}
\vspace{-10pt}
\end{table*}

\begin{table*}[!t]
\centering
\caption{Comparison of Indexing Methods}
\vspace{-6pt}
\label{tab:index_ablation}
\small
\renewcommand{\arraystretch}{0.9}
\setlength{\tabcolsep}{2pt}
\resizebox{\textwidth}{!}{%
\begin{tabular}{@{}
>{\centering\arraybackslash}p{3.8cm}
>{\centering\arraybackslash}p{2.6cm}
>{\centering\arraybackslash}p{2.2cm}
>{\centering\arraybackslash}p{2.4cm}
>{\centering\arraybackslash}p{2.5cm}
>{\centering\arraybackslash}p{3cm}
>{\centering\arraybackslash}p{2.2cm}
>{\centering\arraybackslash}p{2.2cm}
@{}}
\toprule
\multirow{2}{*}{\textbf{Method}}
& \textbf{Evidence}
& \textbf{Positive}
& \textbf{Index-query}
& \textbf{Speedup on own-}
& \textbf{Speedup on common-}
& \textbf{Speedup on}
& \textbf{Synthesis} \\
& \textbf{coverage@3 (\%) $\uparrow$}
& \textbf{hit@3 (\%) $\uparrow$}
& \textbf{latency (ms) $\downarrow$}
& \textbf{valid set ($n$) $\uparrow$}
& \textbf{valid set ($n$) $\uparrow$}
& \textbf{all tasks ($n$) $\uparrow$}
& \textbf{success (\%) $\uparrow$} \\
\midrule
I1: sparse BM25~\cite{robertson2009bm25} & 69.64 & 77.68  & \textbf{5.94} & 3.091$\times$ (102) & 3.132$\times$ (91) & 2.795$\times$ (112) & 91.07  \\

I2: dense indexing~\cite{zhang2025qwen3embedding} & 65.18 & 56.25 & 18.14 & 3.173$\times$ (94) & 3.074$\times$ (91) & 2.635$\times$ (112) & 83.93  \\

I3: dual indexing~\cite{RRF} & 76.79 & 79.46 & 22.64 & \textbf{3.427$\times$} (96) & \textbf{3.391$\times$} (91) & 2.874$\times$ (112) & 85.71  \\

I4: KG w/ GR~\cite{hogan2021knowledge,jeh2003scaling} & 75.89 & 78.57 & 35.09 & 3.154$\times$ (98) & 3.227$\times$ (91) & 2.732$\times$ (112) & 87.50  \\

I5: KG w/ MixR~\cite{hogan2021knowledge} & \textbf{78.57} & \textbf{85.71} & 38.97 & 3.296$\times$ (103) & 3.326$\times$ (91) & \textbf{2.995$\times$} (112) & \textbf{91.96} \\
\bottomrule
\end{tabular}}
\par\smallskip
\begin{minipage}{\textwidth}
\footnotesize\centering
Positive hit@3 measures whether the top-3 chunks returned from the index contain same-task historical evidence with improved QoR. GR denotes graph-ranked retrieval using 85\% structural and 15\% textual restart mass. MixR denotes mixed retrieval over the union of original-query text-RRF and graph-ranked candidates. All variants use code-aware chunks (C2).
\end{minipage}
\vspace{-10pt}
\end{table*}

\begin{table*}[!t]
\centering
\caption{Comparison of Retrieval Strategies}
\vspace{-6pt}
\label{tab:retrieval_ablation}
\small
\renewcommand{\arraystretch}{0.9}
\setlength{\tabcolsep}{3pt}
\resizebox{\textwidth}{!}{%
\begin{tabular}{@{}
>{\centering\arraybackslash}p{3.8cm}
>{\centering\arraybackslash}p{2.6cm}
>{\centering\arraybackslash}p{2.2cm}
>{\centering\arraybackslash}p{2.4cm}
>{\centering\arraybackslash}p{2.5cm}
>{\centering\arraybackslash}p{3cm}
>{\centering\arraybackslash}p{2.2cm}
>{\centering\arraybackslash}p{2.2cm}
@{}}
\toprule
\multirow{2}{*}{\textbf{Method}}
& \textbf{Evidence}
& \textbf{Positive}
& \textbf{Evidence}
& \textbf{Speedup on own-}
& \textbf{Speedup on common-}
& \textbf{Speedup on}
& \textbf{Synthesis} \\
& \textbf{coverage@3 (\%) $\uparrow$}
& \textbf{hit@3 (\%) $\uparrow$}
& \textbf{novelty@3 (\%) $\uparrow$}
& \textbf{valid set ($n$) $\uparrow$}
& \textbf{valid set ($n$) $\uparrow$}
& \textbf{all tasks ($n$) $\uparrow$}
& \textbf{success (\%) $\uparrow$} \\
\midrule
R1: RRF~\cite{RRF}
& 76.79
& 79.46
& 0.00
& \textbf{3.427$\times$} (96)
& 3.400$\times$ (90)
& 2.874$\times$ (112)
& 85.71 \\

R2: CC~\cite{fox1994combination,bruch2024fusion}
& 78.57
& 81.25
& 36.31
& 3.099$\times$ (96)
& 3.151$\times$ (90)
& 2.636$\times$ (112)
& 85.71 \\

R3: MMR~\cite{carbonell1998mmr}
& 76.79
& 79.46
& 17.26
& 3.153$\times$ (99)
& 3.171$\times$ (90)
& 2.760$\times$ (112)
& 88.39 \\

R4: cross-encoder~\cite{nogueira2019passage}
& 77.68
& 81.25
& 50.30
& 3.373$\times$ (101)
& 3.399$\times$ (90)
& 2.994$\times$ (112)
& 90.18 \\

R5: HyDE+RRF~\cite{gao2022precise}
& \textbf{85.71}
& 83.04
& 46.43
& 3.341$\times$ (102)
& \textbf{3.508$\times$} (90)
& \textbf{3.000$\times$} (112)
& \textbf{91.07} \\

R6: HyDE+KG~\cite{gao2022precise,hogan2021knowledge}
& 84.82
& \textbf{87.50}
& 62.50
& 3.359$\times$ (99)
& 3.422$\times$ (90)
& 2.918$\times$ (112)
& 88.39 \\
\bottomrule
\end{tabular}}
\par\smallskip
\begin{minipage}{\textwidth}
\footnotesize\centering
Evidence novelty measures the fraction of retrieved chunks not present in the RRF top-3 set, ignoring rank order. All variants use code-aware chunks (C2). R1--R5 use the dual index (I3), while R6 uses the graph-assisted candidate selection defined in I5.
\par
\end{minipage}
\vspace{-10pt}
\end{table*}

\begin{table*}[!t]
\centering
\caption{Comparison of Generation Strategies}
\vspace{-6pt}
\label{tab:generation_ablation}
\small
\renewcommand{\arraystretch}{0.9}
\setlength{\tabcolsep}{3pt}
\resizebox{\textwidth}{!}{%
\begin{tabular}{@{}
>{\centering\arraybackslash}p{3.8cm}
>{\centering\arraybackslash}p{2.6cm}
>{\centering\arraybackslash}p{2.2cm}
>{\centering\arraybackslash}p{2.4cm}
>{\centering\arraybackslash}p{2.5cm}
>{\centering\arraybackslash}p{3cm}
>{\centering\arraybackslash}p{2.2cm}
>{\centering\arraybackslash}p{2.2cm}
@{}}
\toprule
\multirow{2}{*}{\textbf{Method}}
& \textbf{Proposals}
& \textbf{Input tokens}
& \textbf{Output tokens}
& \textbf{Speedup on own-}
& \textbf{Speedup on common-}
& \textbf{Speedup on}
& \textbf{Synthesis} \\
& \textbf{per task}
& \textbf{per task $\downarrow$}
& \textbf{per task $\downarrow$}
& \textbf{valid set ($n$) $\uparrow$}
& \textbf{valid set ($n$) $\uparrow$}
& \textbf{all tasks ($n$) $\uparrow$}
& \textbf{success (\%) $\uparrow$} \\
\midrule
G0: plan-first~\cite{wang2023plan}
& 1
& 27,475
& \textbf{497}
& 3.068$\times$ (98)
& 3.086$\times$ (96)
& 2.667$\times$ (112)
& 87.50 \\

G1: single-shot
& 1
& \textbf{27,264}
& 567
& 3.341$\times$ (102)
& 3.397$\times$ (96)
& 3.000$\times$ (112)
& 91.07 \\

G2: best-of-three
& 3
& 81,792
& 1,727
& 3.440$\times$ (102)
& 3.504$\times$ (96)
& 3.081$\times$ (112)
& 91.07 \\

G3: tool feedback
& 3
& 83,028
& 1,600
& \textbf{3.497$\times$} (110)
& \textbf{3.697$\times$} (96)
& \textbf{3.420$\times$} (112)
& \textbf{98.21} \\
\bottomrule
\end{tabular}}
\par\smallskip
\begin{minipage}{\textwidth}
\footnotesize\centering
Input/output lengths use API tokens. All variants use code-aware chunks (C2), dual indexing (I3), and HyDE+RRF (R5). G2/G3 reuse G1 as attempt 1. G0 includes a plan within the same 2,048-token cap. G3 receives the original tool feedback, including HLS-reported directive-application errors.
\par
\end{minipage}
\vspace{-10pt}
\end{table*}

\subsection{End-to-End HLS Optimization Quality}

Table~\ref{tab:end_to_end_comparison} compares end-to-end optimization quality and synthesis reliability across LLM-based HLS optimization approaches.
Vanilla LLM directly generates optimization configurations in a single shot, while Structured LLM uses our automatically constructed directive search space without retrieval.
ChatHLS~\cite{li2026chathls} provides LLM-based HLS optimization, whereas RALAD~\cite{ralad} incorporates RAG through embedding-based dense indexing (I2) and top-$k$ retrieval.
We preserve the original optimization workflows of ChatHLS and RALAD while standardizing the LLM, evaluation tasks, synthesis settings, and generation budget for fair comparison.
We compare these methods with our selected single-shot RAG configuration (C2+I3+R5+G1).

\begin{figure}[t]
    \centering
    \includegraphics[width=\linewidth]{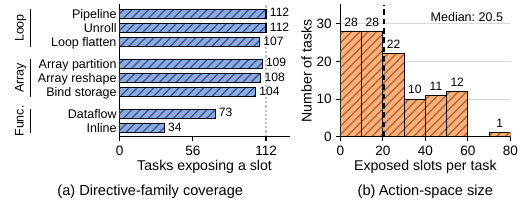}
    \vspace{-20pt}
    \caption{Coverage and size of the automatically constructed action space. (a) Number of tasks exposing at least
  one slot in each directive family. (b) Number of tasks in each ten-slot
  interval of model-visible logical slots.}
    \label{fig:slot_distribution}
    \vspace{-10pt}
\end{figure}

There are several observations.
\textit{\uline{First, explicitly exposing directive optimization opportunities improves HLS optimization even without retrieval.}}
Compared with Vanilla LLM, Structured LLM increases the all-task speedup from $1.179\times$ to $1.768\times$ and synthesis success from $45.54\%$ to $90.18\%$.
Fig.~\ref{fig:slot_distribution} characterizes the automatically constructed directive action spaces across the 112 tasks.
Pipeline and unroll opportunities are exposed for all tasks, while structure-dependent directives, such as dataflow and inline, are exposed selectively according to the target program.
The action spaces contain a median of 20.5 model-visible slots per task, with loop- and array-level directives accounting for most opportunities and larger spaces arising in more structurally complex designs.
These results demonstrate that the framework automatically identifies diverse, task-specific optimization opportunities without manual pragma annotation.

\textit{\uline{Second, effective RAG design further improves downstream optimization quality.}}
Our selected RAG configuration achieves the highest all-task speedup of $3.000\times$, compared with $1.402\times$ and $1.953\times$ for ChatHLS and RALAD, respectively.
The improvement is also observed on the 28 tasks valid for all five methods, indicating that the optimization advantage persists when outcome availability is controlled.
Moreover, the all-task metric includes all 112 tasks and assigns invalid outcomes $1\times$, capturing both optimization quality and unsuccessful proposals.

\textit{\uline{Third, RAG-based optimization can also improve candidate reliability.}}
Our configuration and RALAD achieve synthesis success rates of $91.07\%$ and $92.86\%$, respectively, substantially higher than Vanilla LLM ($45.54\%$) and ChatHLS ($72.32\%$).
These results indicate that incorporating prior optimization knowledge can improve the reliability of generated configurations alongside downstream QoR.

\subsection{Stage Analysis in RAG}

\subsubsection{Chunking}
\textit{\uline{Preserving code context matters more than maximizing evidence coverage.}}
Table~\ref{tab:chunking_ablation} compares different chunking representations in terms of chunk granularity.
As C1 and C2 have similar numbers of chunks and mean chunk lengths, code-aware C2 increases coverage and both own-valid and all-task speedups.
C3 compresses the corpus into substantially fewer and shorter chunks and achieves the highest coverage ($88.39\%$), synthesis success ($88.39\%$), and valid count (99), but yields lower speedup.
This shows that exposing more complete prior configurations does not necessarily translate into better downstream QoR.
Code-structure-aware evidence preserves richer source context and helps the agent assess the applicability of retrieved optimization experience.

\subsubsection{Indexing}
\textit{\uline{Combining complementary textual and structural signals improves indexing effectiveness, while graph ranking alone provides limited benefit.}}
Table~\ref{tab:index_ablation} shows that sparse I1 outperforms dense I2 in coverage, positive hit rate, and all-task speedup.
Combining sparse and dense access in I3 improves optimization quality, achieving the highest own-valid and common-valid speedups of $3.427\times$ and $3.391\times$, respectively.
Beyond purely textual indexing, adding structural graph information provides complementary benefits.
Mixed I5 achieves the highest evidence coverage, positive hit rate, synthesis success, and all-task speedup, but a lower common-valid speedup, indicating that its all-task advantage partly reflects broader valid coverage rather than uniformly stronger optimization.
Graph-ranked I4 does not outperform dual textual indexing, suggesting that structural information is most effective when combined with textual access rather than used alone.
This additional structural reasoning incurs moderate index-query overhead: I1--I3 require 5.94--22.64\,ms, compared with 35.09--38.97\,ms for I4--I5.

\subsubsection{Retrieval}
\textit{\uline{Query enrichment improves optimization, but stronger retrieval metrics do not necessarily yield better QoR.}}
As shown in Table~\ref{tab:retrieval_ablation}, R1, R2, and R3 suggest that simple improvements in evidence coverage, positive hits, or diversity do not consistently improve downstream optimization.
HyDE+RRF (R5) achieves the highest common-valid and all-task speedups, suggesting that hypothetical documents enrich the query with useful optimization context.
However, this benefit does not carry over directly to graph-assisted retrieval (R6).
One possible explanation is that the enriched textual semantics may dilute structural cues from the original target query, making it less aligned with the graph relationships used for structural retrieval.
These results show that retrieval-quality indicators do not necessarily identify the evidence most useful for HLS optimization or translate into better synthesis-verified QoR.

\subsubsection{Generation}
\textit{\uline{Synthesis-guided feedback is more effective than explicit planning or additional sampling.}}
As shown in Table~\ref{tab:generation_ablation}, plan-first G0 provides no benefit over single-shot G1 under the same one-proposal budget.
Increasing the proposal count alone provides only a marginal gain in G2.
In contrast, tool-feedback G3 achieves higher speedup than G2 and increases synthesis success; its higher common-valid speedup further shows that the gain persists on jointly valid tasks.
Because G2 and G3 use the same proposal count and G3 incurs only slightly higher input-token cost, the results favor synthesis-guided feedback over additional independent sampling.

\begin{figure}[t]
    \centering
    \includegraphics[width=0.95\linewidth]{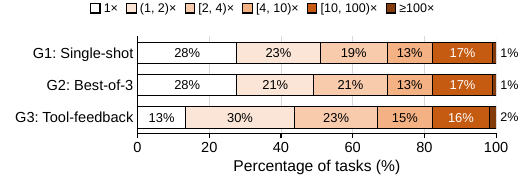}
    \vspace{-10pt}
    \caption{Distribution of task-level speedup across generation strategies. Tool feedback substantially reduces the fraction of tasks with no speedup and shifts more tasks toward higher speedup ranges.}
    \label{fig:speedup_a}
    \vspace{-5pt}
\end{figure}

\begin{figure}[t]
    \centering
    \includegraphics[width=0.95\linewidth]{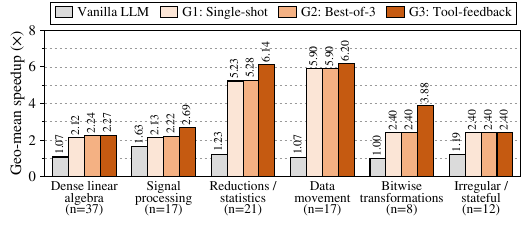}
    \vspace{-10pt}
    \caption{Geometric-mean speedup across computation families. G1--G3 consistently outperform Vanilla LLM, while tool-feedback G3 achieves the highest or comparable speedup across all six families.}
    \label{fig:speedup_b}
    \vspace{-10pt}
\end{figure}

We further analyze the distribution of optimization gains across tasks.
Fig.~\ref{fig:speedup_a} shows that G3 substantially reduces the fraction of tasks with no speedup, while the fraction of extreme ($\geq 10\times$) gains changes only moderately.
Thus, feedback mainly broadens the set of tasks receiving useful optimization rather than relying on a small number of extreme gains.
Across all six computation families in Fig.~\ref{fig:speedup_b}, G1--G3 outperform Vanilla LLM, while G3 achieves the highest or comparable speedup in every family.
The variation across computation families suggests that synthesis feedback is particularly useful when observed bottlenecks can be addressed through localized directive changes, such as unrolling, pipelining, or memory partitioning.
For designs requiring coordinated changes across multiple structures, aggregate synthesis feedback is less instructive.

\subsection{Cross-Stage Insights}
Our results highlight that effective RAG-driven HLS optimization requires more than retrieving relevant evidence.
Automatically constructed directive spaces expose actionable optimization opportunities, while code-aware context preservation, complementary knowledge access, and query enrichment support effective reuse of historical experience.
However, higher retrieval-quality indicators do not consistently translate into better downstream QoR.
The selected C2+I3+R5+G1 configuration achieves a $3.000\times$ all-task speedup under a single-proposal budget, while synthesis-guided feedback further improves speedup to $3.420\times$ with three proposals, outperforming independent sampling under the same budget.
These findings highlight the importance of integrating knowledge retrieval, actionable design exploration, and synthesis feedback for effective agentic HLS optimization.

\section{Conclusion}

This paper investigates what makes retrieval-augmented generation effective for agentic HLS optimization beyond retrieving relevant knowledge. Through a unified framework and systematic evaluation across 112 HLS tasks, we show that retrieval-quality improvements do not consistently translate into better downstream QoR. Effective optimization instead benefits from code-aware context preservation, complementary knowledge access, query enrichment, and synthesis-guided refinement. Our selected single-shot configuration achieves a $3.000\times$ all-task speedup, compared with $1.179\times$ for vanilla LLM and $1.953\times$ for RAG-based RALAD. Synthesis-guided feedback further improves speedup to $3.420\times$ with three proposals. These findings provide practical principles for designing RAG-driven HLS optimizers that integrate knowledge retrieval, actionable design exploration, and synthesis feedback.

\newpage
\bibliographystyle{IEEEtran}
\bibliography{ref}

\end{document}